\documentclass[preprint, aps, prd, nofootinbib, floatfix]{revtex4-1}
\usepackage{graphicx} 
\usepackage{amsmath, amssymb, bm}
\usepackage{hyperref}
\usepackage{siunitx}
\usepackage{booktabs}
\usepackage{array}

\newcommand{\FIRSTAFF}{\affiliation{Department of Physics, University at Buffalo, Buffalo, NY 14260, USA}}

\usepackage{ulem}
\usepackage{tikz}

\begin{document}

\title{Reconstructing Cosmological Gravitational Wave Backgrounds with DECIGO under Foreground Uncertainty}
\author{Diego Rios}
\email[Electronic address: ]{diegorio@buffalo.edu}
\FIRSTAFF
\author{William H. Kinney}
\email[Electronic address: ]{whkinney@buffalo.edu}
\FIRSTAFF
\date{October 2026}

\begin{abstract}
We present Fisher matrix forecasts for DECIGO parameter reconstruction of stochastic gravitational wave backgrounds from first-order phase transitions, scalar-induced gravitational waves, and cosmic strings. For each source, we compare instrument-only forecasts with forecasts that include a binary-neutron-star foreground and its correlated contribution to the cross-correlation variance, and we separately assess the effects that arise from marginalizing over the foreground's local merger rate density $R_0$.

This decomposition allows us to isolate the loss of sensitivity caused by the foreground's presence from the additional degradation in parameter precision that arises when its normalization is unknown and must be jointly fitted. Across all benchmarks normalized to a signal-to-noise ratio of $\rho =10$ in the absence of any foreground, including the binary-neutron-star foreground reduces the signal-to-noise ratio substantially. The penalty from marginalizing over $R_0$ is however strongly source-dependent. These results show that comparable detection significance need not imply comparable parameter precision, as the impact of the foreground uncertainty on source reconstruction depends strongly on spectral morphology and characteristic frequency, and must therefore be assessed on a source-by-source basis.
\end{abstract}
\maketitle

\section{Introduction}
Stochastic gravitational wave backgrounds provide a means of probing early-universe physics. Because gravitational waves interact weakly with matter after production, they can propagate while preserving information from epochs inaccessible to electromagnetic observations. An observed background may, however, contain both cosmological signals and unresolved astrophysical contributions, making foreground modeling essential for interpreting its origin. Recent LISA studies have emphasized the importance of flexible foreground parameterizations and time-dependent, nonstationary foreground modeling~\cite{Kume:2024xvh,Buscicchio:2025zeb}, while predictions for additional extragalactic binary populations show that astrophysical uncertainties can affect both the amplitude and spectral shape of the foreground~\cite{Boileau:2025jkv}. Using simulated LISA data, Ref.~\cite{Pieroni:2020rob} examined how well a stochastic gravitational-wave background could be recovered when the compact-binary foreground amplitude and instrumental noise were uncertain. The challenge of separating cosmological signals from uncertain astrophysical foregrounds is however not unique to LISA.

DECIGO is a proposed space-based gravitational wave observatory with its greatest sensitivity in the decihertz band, between the primary frequency ranges of LISA and ground-based interferometers. Compact binaries produce an important foreground in this band, making DECIGO a useful setting in which to study how foreground contamination and uncertainty affect the reconstruction of cosmological backgrounds. We consider three candidate cosmological sources: first-order phase transitions, scalar-induced gravitational waves, and cosmic strings.

A cosmological first-order phase transition can generate gravitational waves through expanding bubbles and the subsequent motion of the surrounding plasma. Following the double-broken-power-law description used in previous LISA studies~\cite{Gowling:2021gcy}, we parameterize the spectrum via its peak amplitude $\Omega_p$, peak frequency $f_p$, break ratio $r_b$, and intermediate slope $b$. In physical models these spectral parameters are determined by quantities such as the transition strength, inverse duration, transition temperature, and wall velocity~\cite{Caprini:2019egz}. Previous forecasts have examined both the reconstruction of the gravitational wave spectrum and its interpretation in terms of the underlying phase-transition physics~\cite{Hashino:2018wee,Caprini:2024hue}. For this study we work at the phenomenological level, forecasting constraints on these spectral parameters as inferred by DECIGO, with particular emphasis on the effects of foreground contamination and uncertainty.

Scalar-induced gravitational waves are generated at second order by primordial scalar perturbations. A sufficiently enhanced small-scale curvature spectrum can produce an observable stochastic gravitational wave background~\cite{Domenech:2021ztg}, whose amplitude and shape depend on both the primordial curvature spectrum and the expansion history during horizon re-entry. For this forecast, we model the enhancement with a lognormal spectrum characterized by its integrated amplitude $A_s$, characteristic wavenumber $k_*$, and logarithmic width $\Delta$ ~\cite{Pi:2020otn}. We also consider a broken-power-law curvature spectrum to test how the foreground results depend on the assumed spectral shape ~\cite{LISACosmologyWorkingGroup:2025vdz}. While scalar-induced backgrounds have been studied as targets for both LISA and pulsar timing arrays, their reconstruction has not been examined using a DECIGO-specific compact-binary foreground model, making this a natural source to include in a DECIGO-centered forecast.

Cosmic strings are one-dimensional topological defects that may form during symmetry-breaking transitions in the early universe. As the network evolves, oscillating loops radiate gravitational waves whose superposition can produce a stochastic background over a broad range of frequencies. The resulting spectrum depends on the dimensionless string tension $G\mu$, the network evolution, the loop distribution, and the expansion history of the universe, making it a potential probe of both high-energy physics and pre-nucleosynthesis cosmology~\cite{Gouttenoire:2019kij}. Previous reconstruction studies have shown that astrophysical foregrounds can substantially affect the recovery of cosmic string parameters~\cite{Blanco-Pillado:2024aca},  however incorporating a DECIGO-specific compact-binary foreground model remains as an open area of research. We adopt a conventional velocity-dependent one-scale template evaluated under standard cosmology and vary only the string tension.

For each of these sources, the binary-neutron-star (BNS) foreground we utilize comes from recently developed compact-binary foreground spectra for DECIGO generated using binary populations informed by LIGO--Virgo--KAGRA observations \cite{Yamamoto:2026air}. We compare instrument-only forecasts with forecasts that include the full BNS foreground. In the latter case, we consider both a fixed local merger rate density $R_0$ and a joint fit of $R_0$ with the source parameters, followed by marginalization over the merger rate. 

\section{Methodology}\label{Methods}
\subsection{First-Order Phase Transition Source Spectrum}
Following Ref.~\cite{Gowling:2021gcy}, we model the present-day stochastic gravitational wave spectrum sourced by a first-order phase transition as
\begin{equation}
    \Omega_{\rm GW}(f)
    =
    \Omega_p M(s,r_b,b),
    \qquad
    s=\frac{f}{f_p},
\end{equation}
where $\Omega_p$ sets the amplitude, $f_p$ sets the characteristic frequency, and 
\begin{equation}
    r_b=\frac{f_b}{f_p}
\end{equation}
is the ratio of the lower break frequency $f_b$ to $f_p$. The template describes a continuous spectrum with low- and high-frequency asymptotic slopes fixed at $9$ and $-4$, respectively. The parameter $b$ controls the intermediate slope between the lower break and $f_p$. The shape function $M(s , r_b, b)$ is defined as
\begin{equation}
\begin{aligned}
    M(s,r_b,b)
    &=
    s^9
    \left(
    \frac{1+r_b^4}{r_b^4+s^4}
    \right)^{(9-b)/4}
    \left(
    \frac{b+4}{b+4-m+ms^2}
    \right)^{(b+4)/2},
    \\
    m
    &=
    \frac{9r_b^4+b}{r_b^4+1}.
\end{aligned}
\end{equation}
The form of the shape function ensures that $M(1,r_b,b)=1$. The parameter $m$ is chosen so that the first derivative of the spectrum vanishes at $s=1$. For $0<r_b<1$ and the parameter range considered here, this stationary point is the spectral maximum. Consequently, $f_p$ is the peak frequency and $\Omega_p$ is the peak amplitude,
\begin{equation}
    \Omega_{\rm GW}(f_p)=\Omega_p.
\end{equation}
The spectral parameter vector used in the Fisher analysis is
\begin{equation}
\label{eq:fopt-spectral-parameters}
    \boldsymbol{\theta}_{\rm FOPT}
    =
    \left(
    \ln\Omega_p,\,
    \ln\left(\frac{f_p}{\mathrm{Hz}}\right),\,
    r_b,\,
    b
    \right).
\end{equation}
When the merger rate is also fitted, we use the joint parameter vector
\begin{equation}
    \boldsymbol{\Theta}_{\rm FOPT}
    =
    \left(
    \ln\Omega_p,\,
    \ln\left(\frac{f_p}{\mathrm{Hz}}\right),\,
    r_b,\,
    b,\,
    \ln\left(\frac{R_0}{R_{0,\rm fid}}\right)
    \right).
\end{equation}
Here $R_{0,\rm fid}$ is the fiducial value for the merger rate specified below. This phase-transition forecast is conditional on this adopted template, which does not directly constrain the underlying phase transition physics without additional assumptions relating its spectral parameters to the transition dynamics.

\subsection{Scalar-Induced Gravitational Wave Source Spectra}
The generic expectation is that scalar-induced gravitational waves from single-field slow roll inflation will be small~\cite{Kohri:2018awv}. Scalar-induced waves are second-order, so we expect the gravitational wave energy density, $\Omega_{\rm GW}$, and the primordial curvature power spectrum $P_{\zeta}$ to be related as
\begin{equation}
    \Omega_{\rm GW}\sim (P_\zeta)^2.
\end{equation}
Including late-time evolution, this gives approximately $\Omega_{\rm GW} \sim 10^{-22} (P_\zeta / 2 \times 10^{-9})^2$ which is below DECIGO sensitivity by around six orders of magnitude. A detectable background of this source in the decihertz band therefore requires a substantial enhancement of the primordial curvature spectrum on scales much smaller than those directly constrained by the cosmic microwave background; this requires additional early-universe dynamics. Because several mechanisms can produce enhanced small-scale curvature power, we consider two representative parameterizations: a lognormal spectrum and a broken-power-law (BPL) spectrum~\cite{LISACosmologyWorkingGroup:2025vdz,Pi:2020otn}. The lognormal forecast varies its amplitude, characteristic scale, and width. We additionally perform a matched two-parameter comparison in which the lognormal width is held fixed at $\Delta=0.5$ and the BPL shape parameters are held fixed. This comparison isolates the dependence of the foreground results on spectral shape while keeping the number of fitted source parameters the same. 
 
The lognormal template models the primordial curvature spectrum as
\begin{equation}
    \mathcal{P}_{\zeta}^{\rm LN}(k)
    =
    \frac{A_s}{\sqrt{2\pi}\,\Delta}
    \exp\left[
    -\frac{\ln^2(k/k_*)}{2\Delta^2}
    \right],
\end{equation}
where $A_s$ is the integrated power 
\begin{equation}
    A_s
    =
    \int_0^\infty \frac{dk}{k}\,
    \mathcal{P}_{\zeta}(k).
\end{equation}
Because $\Delta>0$, the curvature spectrum reaches its maximum at $k=k_*$, with peak height
\begin{equation}
    \mathcal{P}_{\zeta}(k_*)
    =
    \frac{A_s}{\sqrt{2\pi}\,\Delta}.
\end{equation}
Here, $k_*$ is the comoving wavenumber at the peak of the curvature spectrum, expressed in $\mathrm{Mpc}^{-1}$, while $\Delta$ is its dimensionless standard deviation in $\ln k$. For the fiducial lognormal width we adopt below, Ref~\cite{Yuan:2021qgz} illustrates the low-frequency behavior of the induced gravitational-wave spectrum and compares it with a $k^3$ tail. For our curvature-spectrum templates, the induced gravitational wave spectrum is obtained from a common radiation-era convolution. In keeping with Ref.~\cite{LISACosmologyWorkingGroup:2025vdz}, we define dimensionless scalar wavenumbers
\begin{equation}
    u=\frac{|\mathbf{k}-\mathbf{p}|}{k},
    \qquad
    v=\frac{p}{k},
\end{equation}
where $k=|\mathbf{k}|$ and $p=|\mathbf{p}|$. Their physical integration domain is $v>0$ and $|1-v|\leq u\leq 1+v$. For numerical evaluation, we introduce
\begin{equation}
    t=u+v-1,
    \qquad
    s=u-v,
\end{equation}
with the inverse relations
\begin{equation}
    u=\frac{t+s+1}{2},
    \qquad
    v=\frac{t-s+1}{2}.
\end{equation}
During radiation domination, the oscillation-averaged kernel in the
deep-subhorizon limit $k \eta \rightarrow \infty$ is
\begin{equation}
    \overline{I_{\rm RD}^{2}(t,s,k\eta\rightarrow\infty)}
    =
    \frac{I_A^2(u,v)}{2(k\eta)^2}
    \left[I_B^2(u,v)+I_C^2(u,v)\right],
\end{equation}
where
\begin{align}
I_A(u,v) &= \frac{3(u^2 +v^2 -3)}{4u^3v^3}, \\
I_B(u,v) &= -4uv + (u^2+v^2-3) \ln\left| \frac{3-(u+v)^2}{3-(u-v)^2} \right|, \\
I_C(u,v) &= \pi(u^2 + v^2 -3)\Theta(u+v - \sqrt{3} \ ).
\end{align}
The overline denotes an average over oscillations, $\eta$ is the conformal time, and $\Theta(u+v - \sqrt{3} \ )$ is the Heaviside function. The logarithmic feature at $u+v=\sqrt{3}$ corresponds to the radiation-era resonance. For the smooth curvature spectra considered here, the resonance is integrable and the resulting convolution remains finite. Assuming Gaussian primordial curvature perturbations, the oscillation-averaged tensor power spectrum is given by
\begin{equation}
\begin{aligned}
\overline{\mathcal{P}_{h}(\eta,k)}
={}&
4\int_{0}^{\infty}dt\int_{0}^{1}ds\,
\left[
\frac{t(2+t)(1-s^2)}
{(1-s+t)(1+s+t)}
\right]^2
\overline{I_{\rm RD}^{2}(t,s,k,\eta)}
\\[8pt]
&\times
\mathcal{P}_{\zeta}\left(
k\frac{t+s+1}{2}
\right)
\mathcal{P}_{\zeta}\left(
k\frac{t-s+1}{2}
\right).
\end{aligned}
\end{equation}
The integrand is even under $s\rightarrow-s$, allowing the original interval $-1\leq s\leq1$ to be restricted to $0\leq s\leq1$ and giving the overall factor of four in the transformed convolution. The kernel describes the production and propagation of the tensor modes and therefore depends on the background expansion history. At a time $\eta_f$ after gravitational wave production has ended, the fractional gravitational wave energy density per logarithmic interval in wavenumber is
\begin{equation}
    \Omega_{\rm GW}(\eta_f,k)
    =
    \frac{1}{24}
    \left(
    \frac{k}{\mathcal{H}(\eta_f)}
    \right)^2
    \overline{\mathcal{P}_h(\eta_f,k)}.
\end{equation}
At $\eta_f$ the relevant modes are inside the horizon, and $\mathcal{H}=a'/a$ is the conformal Hubble parameter. After production, gravitational waves redshift as radiation. Accounting for the change in the effective relativistic degrees of freedom, the present-day spectrum is
\begin{equation}
    \Omega_{{\rm GW},0}(k)h^2
    =
    \Omega_{r,0}h^2
    \left(
    \frac{g_*(\eta_f)}{g_*^0}
    \right)
    \left(
    \frac{g_{*,s}^0}{g_{*,s}(\eta_f)}
    \right)^{4/3}
    \Omega_{\rm GW}(\eta_f,k).
\end{equation}
Here, $\Omega_{r,0}$ is the present radiation density parameter, while $g_*$ and $g_{*,s}$ denote the effective relativistic degrees of freedom in the energy and entropy densities, respectively. The dimensionless quantity $h$ is defined by $H_0=100h\,\mathrm{km\,s^{-1}\,Mpc^{-1}}$. We adopt $h=0.674$ and $\Omega_{r,0}h^2=4.2\times10^{-5}$. For the change in the relativistic degrees of freedom, we use
\begin{equation}
    c_g
    =
    \frac{g_*(\eta_f)}{g_*^0}
    \left(
    \frac{g_{*,s}^0}{g_{*,s}(\eta_f)}
    \right)^{4/3}
    =
    0.39.
\end{equation}
The present-day comoving wavenumber is related to the observed frequency by
\begin{equation}
    f
    =
    \frac{k}{2\pi a_0}
    \simeq
    1.546\times10^{-15}
    \left(
    \frac{k}{\mathrm{Mpc}^{-1}}
    \right)
    \mathrm{Hz},
\end{equation}
where $a_0=1$. The quantity $f_*$ is the frequency corresponding to the primordial scale $k_*$ and need not coincide exactly with the peak of the resulting gravitational wave spectrum. For the three-parameter lognormal forecast, the source parameter vector is
\begin{equation}
    \boldsymbol{\theta}_{\rm LN}
    = \left( \ln A_s,\, \ln\left(\frac{k_*}{\mathrm{Mpc}^{-1}}\right),\, \ln\Delta \right).
\end{equation}
In the matched two-parameter comparison with the BPL template, $\Delta$ is held fixed at $\Delta_{\rm fid} = 0.5$ and $\ln\Delta$ is removed from this vector, leaving $(\ln A_s,\, \ln(k_*/\mathrm{Mpc}^{-1}))$. When the merger rate is also fitted, $\ln(R_0/R_{0,\rm fid})$ is appended to whichever source vector is used. For the three-parameter forecast this gives
\begin{equation}
    \boldsymbol{\Theta}_{\rm LN}
    =
    \left(
    \ln A_s,\,
    \ln\left(\frac{k_*}{\mathrm{Mpc}^{-1}}\right),\,
    \ln\Delta,\,
    \ln\left(\frac{R_0}{R_{0,\rm fid}}\right)
    \right).
\end{equation}
For the BPL template we take
\begin{equation}
\mathcal{P}_{\zeta}^{\rm BPL}(k)
=
A_{\rm pk}
\left[
\frac{\alpha+\beta}{
\beta(k/k_*)^{-\alpha/\gamma_{\rm BPL}}
+
\alpha(k/k_*)^{\beta/\gamma_{\rm BPL}}
}
\right]^{\gamma_{\rm BPL}},
\end{equation}
where at the peak
\begin{equation}
\mathcal{P}_{\zeta}^{\rm BPL}(k_*)
=
A_{\rm pk}.
\end{equation}
Unlike $A_s$ in the lognormal model, $A_{\rm pk}$ is the peak height rather than the integrated curvature power. The parameter $\alpha>0$ controls the growth below the peak, $\beta>0$ controls the decay above the peak, and $\gamma_{\rm BPL}$ controls how smoothly the two regimes connect. Far below the peak,
\begin{equation}
\mathcal{P}_{\zeta}^{\rm BPL}(k)
\simeq
A_{\rm pk}
\left(
\frac{\alpha+\beta}{\beta}
\right)^{\gamma_{\rm BPL}}
\left(
\frac{k}{k_*}
\right)^\alpha,
\qquad k\ll k_*,
\end{equation}
and far above it
\begin{equation}
\mathcal{P}_{\zeta}^{\rm BPL}(k)
\simeq
A_{\rm pk}
\left(
\frac{\alpha+\beta}{\alpha}
\right)^{\gamma_{\rm BPL}}
\left(
\frac{k}{k_*}
\right)^{-\beta},
\qquad k\gg k_*.
\end{equation}
We adopt the fixed shape parameters
\begin{equation}
\alpha=3.11,
\qquad
\beta=0.221,
\qquad
\gamma_{\rm BPL}=1.25.
\end{equation}
For $\gamma_{\rm BPL} = 1$, our curvature template reduces to the form studied in Ref.~\cite{Li:2024lxx}, which gives an analytic approximation to the induced gravitational-wave spectrum. For our adopted value, the convolution is instead evaluated numerically. Only $\ln A_{\rm pk}$ and $\ln k_*$ are varied in the BPL Fisher analysis. These shape parameters were chosen following Ref.~\cite{LISACosmologyWorkingGroup:2025vdz} because they approximate a curvature spectrum generated by a single-field ultra-slow-roll model. The source parameter vector used in the Fisher analysis for this template is then
\begin{equation}
    \boldsymbol{\theta}_{\rm BPL}
    =
    \left(
    \ln A_{\rm pk},\,
    \ln\left(\frac{k_*}{\mathrm{Mpc}^{-1}}\right)
    \right).
\end{equation}
When the merger rate is also fitted, we use the joint parameter vector
\small\begin{equation}
    \boldsymbol{\Theta}_{\rm BPL}
    =
    \left(
    \ln A_{\rm pk},\,
    \ln\left(\frac{k_*}{\mathrm{Mpc}^{-1}}\right),\,
    \ln\left(\frac{R_0}{R_{0,\rm fid}}\right)
    \right).
\end{equation}
These scalar-induced forecasts assume Gaussian primordial curvature perturbations, radiation-era gravitational wave production, and a standard thermal history. Departures from any of these assumptions would modify both the spectral shape and amplitude of the resulting background.

For the numerical evaluation of the convolution integral, we transform the integration variable according to
\begin{equation}
z=\ln(1+t)
\end{equation}
and divide the integral at the radiation-era resonance,
\begin{equation}
z_{\rm res}
=
\ln\sqrt{3}
=
\frac{1}{2}\ln 3,
\end{equation}
so that no quadrature node evaluates the logarithmic singularity directly. For the lognormal spectrum, we use $384$ Gauss--Legendre quadrature points and truncate the scalar-wavenumber integration ten logarithmic widths above the curvature-spectrum peak. Because the BPL spectrum has power-law rather than exponentially suppressed tails, its integration range is controlled independently of the lognormal width; we use $192$ Gauss--Legendre quadrature points and extend the transformed integration range by $z_{\rm tail}=8$. To check that the predicted gravitational-wave spectra are not sensitive to the adopted integration settings, we recompute them with more quadrature points and a wider integration range. For the lognormal benchmarks, increasing the quadrature order from $384$ to $512$ and extending the cutoff from ten to twelve logarithmic widths changed $\Omega_{\rm GW}$ by at most $2.2\times10^{-5}$ of the corresponding higher-resolution spectrum's sampled peak amplitude. This check used $18$ frequencies per benchmark. For the $f_*=1\,\mathrm{Hz}$ BPL benchmark, increasing the quadrature order from $192$ to $256$ and extending $z_{\rm tail}$ from $8$ to $10$ gave a maximum fractional difference of $6.99\times10^{-5}$ across nine logarithmically spaced frequencies between $0.03$ and $30\,\mathrm{Hz}$.

\subsection{Cosmic String Gravitational Wave Source Spectrum}
Using the template repository accompanying Ref.~\cite{Dimitriou:2025bvq}, we model the stochastic gravitational wave background from conventional local cosmic strings in the Nambu--Goto approximation. The dimensionless string tension is denoted by $G\mu$, where $G$ is Newton’s constant. We adopt the velocity-dependent one-scale (VOS) model under standard $\Lambda$CDM cosmology, using the Saikawa--Shirai evolution of the relativistic degrees of freedom. The loop and emission parameters are fixed to $\alpha_{\rm loop}=0.1$, $\Gamma=50$, and $q=4/3$. The initial length of a loop formed at time $t_i$ is $\ell_i=\alpha_{\rm loop}t_i$. The total gravitational wave power emitted by a loop is $P_{\rm GW}=\Gamma G\mu^2$, while its distribution among harmonic modes follows $P_n\propto n^{-q}$. In the VOS model, the long-string network is characterized by a correlation length
\begin{equation}
L(t)=\xi(t)t,
\end{equation}
where $\xi(t)$ is dimensionless, together with the root-mean-square string velocity $\bar{v}(t)$. Their coupled evolution describes the approach of the network toward a scaling regime in which its characteristic length remains proportional to cosmic time. Energy lost by the long string network produces closed loops, whose number density provides the source population for the gravitational wave background. Rather than recomputing the VOS network evolution, loop distribution, and harmonic sum, we use the authors’ precomputed present-day spectra. The template file contains three columns:
\begin{equation}
\log_{10}(G\mu),\qquad
\log_{10}\left(\frac{f}{\mathrm{Hz}}\right),\qquad
\log_{10}\left(h^2\Omega_{{\rm GW},0}\right),
\end{equation}
evaluated on a grid of 86 string tensions and 137 frequencies. We linearly interpolate the logarithmic spectrum to the values of $\ln{(G\mu)}$ and $\ln{f}$ required by the DECIGO calculation without extrapolating beyond the tabulated domain. Because the table provides $h^2\Omega_{{\rm GW},0}$, we divide the tabulated values by $h^2$, using $h=0.674$, to obtain $\Omega_{{\rm GW},0}$ before performing the strain conversion. DECIGO-specific operations, including the conversion from $\Omega_{{\rm GW},0}$ to strain, the addition of the BNS foreground, and the SNR and Fisher calculations, are performed independently in our analysis. The cosmic string source parameter vector is
\begin{equation}
\boldsymbol{\theta}_{\rm CS}
=
\left(
\ln(G\mu)
\right).
\end{equation}
When the BNS merger rate is also fitted, we use the joint parameter vector
\begin{equation}
\boldsymbol{\Theta}_{\rm CS}
=
\left(
\ln(G\mu),\,
\ln\left(\frac{R_0}{R_{0,\rm fid}}\right)
\right).
\end{equation}
This cosmic string forecast is dependent on the adopted VOS template, with its loop distribution, emission prescription, cosmological history, and relativistic degrees of freedom held fixed. Variations in the loop distribution or emission prescription would modify the amplitude and spectral shape of the resulting background, while changes to the assumed cosmological history or relativistic degrees of freedom would shift its characteristic frequency.

\subsection{DECIGO Sensitivity, BNS foreground, and Signal-to-Noise Ratio}
We convert the gravitational wave energy density to a strain power spectral density using
\begin{equation}
S_h^{\rm DECIGO}(f)
=
\frac{3H_0^2}{10\pi^2}
\frac{\Omega_{\rm GW}(f)}{f^3},
\end{equation}
where
\begin{equation}
H_0
=
67.4\ {\rm km\,s^{-1}\,Mpc^{-1}}
=
2.185\times10^{-18}\ {\rm s}^{-1}.
\end{equation}
This conversion is applied to both the source signal and the BNS foreground energy density spectrum. We model the DECIGO instrument noise using the analytic fit from Ref.~\cite{Yagi:2011wg}, which gives the strain noise power spectral density used for each effective DECIGO channel as
\begin{equation}
\begin{aligned}
S_n^{\rm DECIGO}(f)
&=
\Bigg\{
7.05\times10^{-48}
\left[
1+
\left(\frac{f}{f_d}\right)^2
\right]
\\
&\quad+
4.8\times10^{-51}
\left(\frac{f}{1\,{\rm Hz}}\right)^{-4}
\frac{1}{
1+\left(\frac{f}{f_d}\right)^2
}
\\
&\quad+
5.33\times10^{-52}
\left(\frac{f}{1\,{\rm Hz}}\right)^{-4}
\Bigg\}
\,{\rm Hz}^{-1},
\end{aligned}
\end{equation}
with
\begin{equation}
f_d = 7.36 \ {\rm Hz}.
\end{equation}
We introduce a foreground contribution from BNS mergers generated using the scripts provided by Ref.~\cite{Yamamoto:2026air}. We generated three foreground tables with local merger rate densities
\begin{equation}
R_0
=
90,\ 100,\ 110\ 
\mathrm{Gpc}^{-3}\mathrm{yr}^{-1},
\end{equation}
which serve as finite-difference evaluation points for estimating the foreground derivative with respect to $\ln R_0$, rather than bounds on the inferred merger rate or assumed observational uncertainties. Here, $R_0$ is the local BNS merger-rate density, defined as the number of mergers per unit comoving volume and per unit source-frame time at redshift zero. The foreground generation scripts were modified to accept a random seed option. We used seed 42 and $1000$ mass samples in each calculation, ensuring that the same sampled masses were used for all three merger rates. This common sampling reduces Monte Carlo fluctuations between the tables and helps isolate changes associated with the merger rate. We retain the binary-detection threshold of $15$ and the eight-channel network used in the foreground simulation. This channel count applies to the compact-binary analysis used to generate the foreground tables and differs from the $N_{\rm corr}=2$ independent cross-correlations used in the stochastic forecast below. The spectrum generated at
\begin{equation}
R_{0,\rm fid} = 100\ \mathrm{Gpc}^{-3}\mathrm{yr}^{-1}
\end{equation}
defines the fiducial BNS foreground. The spectra generated at
\begin{equation}
R_{0,-} = 90\ \mathrm{Gpc}^{-3}\mathrm{yr}^{-1},
\qquad
R_{0,+} = 110\ \mathrm{Gpc}^{-3}\mathrm{yr}^{-1}
\end{equation}
are used to estimate the response of the foreground spectrum to variations in the merger rate via the centered finite difference
\begin{equation}
\left.
\frac{\partial\Omega_{\rm fg}(f;R_0)}
{\partial\ln R_0}
\right|_{R_{0,\rm fid}}
\simeq
R_{0,\rm fid}
\frac{
\Omega_{\rm fg}(f;R_{0,+})
-
\Omega_{\rm fg}(f;R_{0,-})
}{
R_{0,+}-R_{0,-}
}.
\end{equation}
At the fiducial point, differentiation with respect to $\ln(R_0/R_{0,\rm fid})$ is equivalent to differentiation with respect to $\ln R_0$. We consider three forecast treatments. In this work, ``full BNS foreground'' denotes the total gravitational wave foreground produced by the simulated BNS population. The instrument-only treatment is an idealized reference case in which no BNS foreground is included, with effective power spectral density
\begin{equation}
P_{\rm instrument}(f) = S_n^{\rm DECIGO}(f).
\end{equation}
This baseline allows us to isolate the loss of sensitivity caused by introducing the BNS foreground. For both full-foreground treatments, the effective power spectral density is
\begin{equation}
P_{\rm full}(f)
=
S_n^{\rm DECIGO}(f)
+
S_h^{\rm fg}(f;R_{0,\rm fid}).
\end{equation}
Because the BNS foreground is correlated between the detectors, it also contributes to the variance of the cross-correlation estimator. We therefore define the spectral variance denominators
\begin{equation}
\mathcal{D}_{\rm instrument}(f)
=
P_{\rm instrument}^2(f)
\end{equation}
and
\begin{equation}
\mathcal{D}_{\rm full}(f)
=
P_{\rm full}^2(f)
+
\gamma^2(f)
\left[
S_h^{\rm fg}(f;R_{0,\rm fid})
\right]^2.
\end{equation}
The second term in $\mathcal{D}_{\rm full}(f)$ accounts for fluctuations in the correlated BNS cross-power. When the rate is fixed, $R_0$ is held at its fiducial value and only the source parameters are varied. In the rate-marginalized treatment, the source parameters and $\ln(R_0/R_{0,\rm fid})$ are fitted jointly. Both full-foreground treatments use the same fiducial variance denominator and therefore have the same source SNR. Their difference arises from marginalization over the jointly fitted merger rate. The source SNR is
\begin{equation}
\rho_X^2
=
2T_{\rm obs}N_{\rm corr}
\int_{f_{\rm min}}^{f_{\rm max}}
df\,
\frac{
\gamma^2(f)
\left[S_h^{\rm DECIGO}(f)\right]^2
}{
\mathcal{D}_X(f)
},
\qquad
X\in\{\mathrm{instrument},\mathrm{full}\},
\end{equation}
for the following values
\begin{equation}
T_{\rm obs}=4\,{\rm yr},
\qquad
N_{\rm corr}=2,
\qquad
f_{\rm min}=0.01\,{\rm Hz},
\qquad
f_{\rm max}=100\,{\rm Hz},
\qquad
\gamma(f) = 1.
\end{equation}
Here, $T_{\rm obs}$ is the observation time, $N_{\rm corr}$ is the number of statistically independent cross-correlations, and $\gamma(f)$ is the overlap reduction function. We evaluate all source forecasts over the common interval $0.01\leq f/{\rm Hz}\leq100$. This range includes the extended spectral tails of the source models, while frequencies outside DECIGO’s most sensitive band receive little statistical weight because of the increasing instrumental noise.

\subsection{Fiducial Source Models and SNR Normalization}
For each benchmark, we fix the parameters controlling its characteristic frequency and spectral shape and then choose its amplitude parameter so that the instrument-only SNR is
\begin{equation}
\rho_{\rm instrument}=10.
\end{equation}
The resulting fiducial source spectrum is held fixed across all three foreground treatments. For the first-order phase-transition benchmark, we adopt
\begin{equation}
f_p=1,{\rm Hz},
\qquad
r_b=0.3,
\qquad
b=1.0,
\qquad
\Omega_p=6.71237\times10^{-15}.
\end{equation}
The value of $\Omega_p$ gives $\rho_{\rm instrument}=10$. For the lognormal scalar-induced gravitational wave model, we adopt
\begin{equation}
\Delta_{\rm fid}=0.5,
\end{equation}
and consider two characteristic-scale benchmarks. $\ln\Delta$ is varied about this fiducial value together with $\ln A_s$ and $\ln k_*$. Using the frequency--wavenumber relation given above, we consider two characteristic frequencies with benchmarks
\begin{align}
f_*=1\,\mathrm{Hz}: &\qquad k_*=6.46710\times10^{14}\,\mathrm{Mpc}^{-1}, \nonumber\\
                    &\qquad A_s=2.05903\times10^{-5}, \\[6pt]
f_*=0.1\,\mathrm{Hz}: &\qquad k_*=6.46710\times10^{13}\,\mathrm{Mpc}^{-1}, \nonumber\\
                      &\qquad A_s=7.63985\times10^{-6}.
\end{align}

For the broken-power-law template, we use the same two characteristic scales and the fixed shape parameters specified above. The corresponding fiducial benchmarks are
\begin{align}
f_*=1\,\mathrm{Hz}: &\qquad k_*=6.46710\times10^{14}\,\mathrm{Mpc}^{-1}, \nonumber\\
                    &\qquad A_{\rm pk}=1.07540\times10^{-5}, \\[6pt]
f_*=0.1\,\mathrm{Hz}: &\qquad k_*=6.46710\times10^{13}\,\mathrm{Mpc}^{-1}, \nonumber\\
                      &\qquad A_{\rm pk}=4.34784\times10^{-6}.
\end{align}
As noted above, the shape parameters are held fixed and only the amplitude and characteristic scale are varied, keeping the number of fitted parameters the same as in the lognormal case.

For the cosmic string benchmark, we retain the VOS parameters and cosmological assumptions specified above. Interpolating the tabulated spectra, we find that the tension corresponding to $\rho_{\rm instrument}=10$ is
\begin{equation}
(G\mu)_{\rm fid}=2.64086\times10^{-20}.
\end{equation}

\subsection{Fisher Matrix}
Let $\widehat{C}(f)$ denote the cross-correlation estimator of the strain power spectrum. We approximate its likelihood as a Gaussian and assume that different frequency bins are statistically independent. For the instrument-only and fixed-rate forecasts, the fitted parameter vector is the source vector $\boldsymbol{\theta}$. When the BNS merger rate is also fitted, the joint vector is
$\boldsymbol{\Theta}=(\boldsymbol{\theta}, \ln(R_0/R_{0,\rm fid}))$. The modeled strain spectrum is
\begin{equation}
\mathcal{S}_X(f)
=
\begin{cases}
S_h^{\rm DECIGO}(f;\boldsymbol{\theta}),
&
X=\mathrm{instrument},
\\[1ex]
S_h^{\rm DECIGO}(f;\boldsymbol{\theta})
+
S_h^{\rm fg}(f;R_0),
&
X=\mathrm{full}.
\end{cases}
\end{equation}
Let $\boldsymbol{p}$ denote the parameter vector fitted in a given treatment, such that $\boldsymbol{p}=\boldsymbol{\theta}$ for the instrument-only and fixed-rate forecasts and $\boldsymbol{p}=\boldsymbol{\Theta}$ when the BNS merger rate is fitted jointly. For compactness, the dependence of $\mathcal{S}_X(f)$ on the fitted parameter vector $\boldsymbol{p}$ is left implicit. Under the fixed-covariance and weak-signal approximations, the Gaussian likelihood can be written as
\begin{equation}
-2\ln\mathcal{L}_X(\boldsymbol{p})
=
2T_{\rm obs}N_{\rm corr}
\int_{f_{\rm min}}^{f_{\rm max}}df\,
\frac{
\left[
\widehat{C}(f)
-
\gamma(f)\mathcal{S}_X(f)
\right]^2
}{
\mathcal{D}_X(f)
}.
\end{equation}
The spectral variance denominator $\mathcal{D}_X(f)$ is held fixed at its fiducial value. Thus, in the joint fit, $S_h^{\rm fg}(f;R_0)$ varies in the modeled mean, while $\mathcal{D}_{\rm full}(f)$ remains evaluated at $R_{0,\rm fid}$. This is the fixed-covariance approximation. For the forecast, we use the noise-averaged fiducial data
\begin{equation}
\widehat{C}(f)
=
\left.
\gamma(f)\mathcal{S}_X(f)
\right|_{\boldsymbol{p}=\boldsymbol{p}_{\rm fid}}.
\end{equation}
The Fisher matrix is the curvature of the log-likelihood at this fiducial point,
\begin{equation}
F_{ab}^{(X)}
=
-
\left.
\frac{\partial^2\ln\mathcal{L}_X}
{\partial p_a\partial p_b}
\right|_{\boldsymbol{p}
=\boldsymbol{p}_{\rm fid}}.
\end{equation}
Evaluating this expression gives
\begin{equation}
F_{ab}^{(X)}
=
2T_{\rm obs}N_{\rm corr}
\int_{f_{\rm min}}^{f_{\rm max}}df\,
\frac{\gamma^2(f)}
{\mathcal{D}_X(f)}
\left.
\frac{\partial\mathcal{S}_X(f)}
{\partial p_a}
\frac{\partial\mathcal{S}_X(f)}
{\partial p_b}
\right|_{\boldsymbol{p}
=\boldsymbol{p}_{\rm fid}}.
\end{equation}
The parameter covariance matrix is approximated by the inverse Fisher matrix. When the BNS merger rate is held fixed, the source-parameter covariance is
\begin{equation}
\boldsymbol{\Sigma}_{\rm fixed}
=
\left(
\boldsymbol{F}_{\boldsymbol{\theta}\boldsymbol{\theta}}
\right)^{-1}.
\end{equation}
When the merger rate is fitted jointly with the source parameters, we first invert the complete Fisher matrix and then extract its source parameter block
\begin{equation}
\boldsymbol{\Sigma}_{\rm marg} =
\left(
\boldsymbol{F}_{\rm joint}^{-1}
\right)_{\boldsymbol{\theta}\boldsymbol{\theta}}.
\end{equation}
The latter procedure marginalizes over the uncertainty in $R_0$ and propagates its degeneracies with the source parameters into their reported constraints. The marginalized one-dimensional $1\sigma$ uncertainty in a source parameter $\theta_i$ is
\begin{equation}
\sigma(\theta_i)
=
\sqrt{\Sigma_{ii}}.
\end{equation}
The likelihood and Fisher matrix introduced above use the weak-signal approximation for the target cosmological background. In this limit, the target background’s contribution to the variance of the cross-correlation estimator is neglected relative to the instrumental noise and BNS foreground. This approximation can fail when the target background contributes appreciably to the estimator variance. Ref.~\cite{Liang:2024ulf} shows that neglecting this contribution can overestimate the signal-to-noise ratio when the target background power becomes comparable to the effective noise power. We test the consistency of this approximation by calculating
\begin{equation}
\mathcal{R}_{X}(f)
=
\frac{
S_h^{\rm DECIGO}(f;\boldsymbol{\theta}_{\rm fid})
}{
P_X(f)
},
\qquad
X\in\{\mathrm{instrument},\mathrm{full}\}.
\end{equation}
The condition $\mathcal{R}_X(f)\ll1$ indicates that the target background is subdominant to the effective noise, making it self-consistent to neglect its contribution to the estimator variance.
This condition does not determine whether the correlated BNS foreground contribution can also be neglected. We assess the importance of that contribution using
\begin{equation}
\mathcal{F}_{\rm fg}(f)
=
\frac{
S_h^{\rm fg}(f;R_{0,\rm fid})
}{
P_{\rm full}(f)
}.
\end{equation}
The fractional contribution omitted by retaining only $P_{\rm full}^2(f)$ in the full-foreground variance denominator is therefore
\begin{equation}
\frac{
\gamma^2(f)
\left[S_h^{\rm fg}(f;R_{0,\rm fid})\right]^2
}{
P_{\rm full}^2(f)
}
=
\gamma^2(f)\mathcal{F}_{\rm fg}^2(f).
\end{equation}
Table~\ref{tab:weak-signal-check} reports both the target weak-signal ratios and the maximum foreground fraction.
\begin{table}[t]
\centering
\caption{
Consistency diagnostics for each fiducial source benchmark where scalar-induced gravitational waves are denoted as SIGW. The second and third columns give the maximum target-background fraction $S_h^{\rm DECIGO}(f;\boldsymbol{\theta}_{\rm fid})/P_X(f)$ for the instrument-only and full-foreground treatments. The final column gives the maximum BNS foreground fraction $\mathcal{F}_{\rm fg}(f)=S_h^{\rm fg}(f)/P_{\rm full}(f)$. The target ratios are much smaller than unity, confirming the validity of the weak-signal approximation for the cosmological backgrounds. By contrast, the BNS foreground fraction is not negligible, so its correlated contribution is retained in the full foreground variance.
}
\label{tab:weak-signal-check}
\scriptsize
\begin{tabular}{|l|c|c|c|}
\hline
Benchmark
&
$\max_f\mathcal{R}_{\rm instrument}(f)$
&
$\max_f\mathcal{R}_{\rm full}(f)$
&
$\max_f\mathcal{F}_{\rm fg}(f)$
\\
\hline
First-order phase transition
&
$8.04\times10^{-4}$
&
$4.41\times10^{-4}$
&
$7.90\times10^{-1}$
\\
\hline
Lognormal SIGWs, $f_*=1\,{\rm Hz}$
&
$1.01\times10^{-3}$
&
$2.63\times10^{-4}$
&
$7.90\times10^{-1}$
\\
\hline
Lognormal SIGWs, $f_*=0.1\,{\rm Hz}$
&
$1.69\times10^{-3}$
&
$4.03\times10^{-4}$
&
$7.90\times10^{-1}$
\\
\hline
Broken-power-law SIGWs, $f_*=1\,{\rm Hz}$
&
$9.85\times10^{-4}$
&
$2.39\times10^{-4}$
&
$7.90\times10^{-1}$
\\
\hline
Broken-power-law SIGWs, $f_*=0.1\,{\rm Hz}$
&
$1.28\times10^{-3}$
&
$3.14\times10^{-4}$
&
$7.90\times10^{-1}$
\\
\hline
Cosmic strings
&
$9.51\times10^{-4}$
&
$2.43\times10^{-4}$
&
$7.90\times10^{-1}$
\\
\hline
\end{tabular}
\end{table}
The largest target-background ratio is approximately $1.69\times10^{-3}$, so the cosmological background contributes less than $0.2\%$ of the effective strain power spectral density for every benchmark and foreground treatment. However, the BNS foreground reaches approximately $79\%$ of $P_{\rm full}$ near $0.15\,{\rm Hz}$. Therefore, the additional correlated-foreground variance term can reach approximately $0.79^2\simeq0.62$ times $P_{\rm full}^2$ and cannot be neglected in the full-foreground forecasts. The foreground fraction is identical across the benchmarks to the
reported precision because all forecasts use the same DECIGO instrument-noise model and fiducial BNS foreground.

\section{Results}\label{results}
\subsection{Forecast for Gravitational Waves from a First-Order Phase Transition}
\begin{figure}[t]
    \centering
    \includegraphics[width=0.98\linewidth]{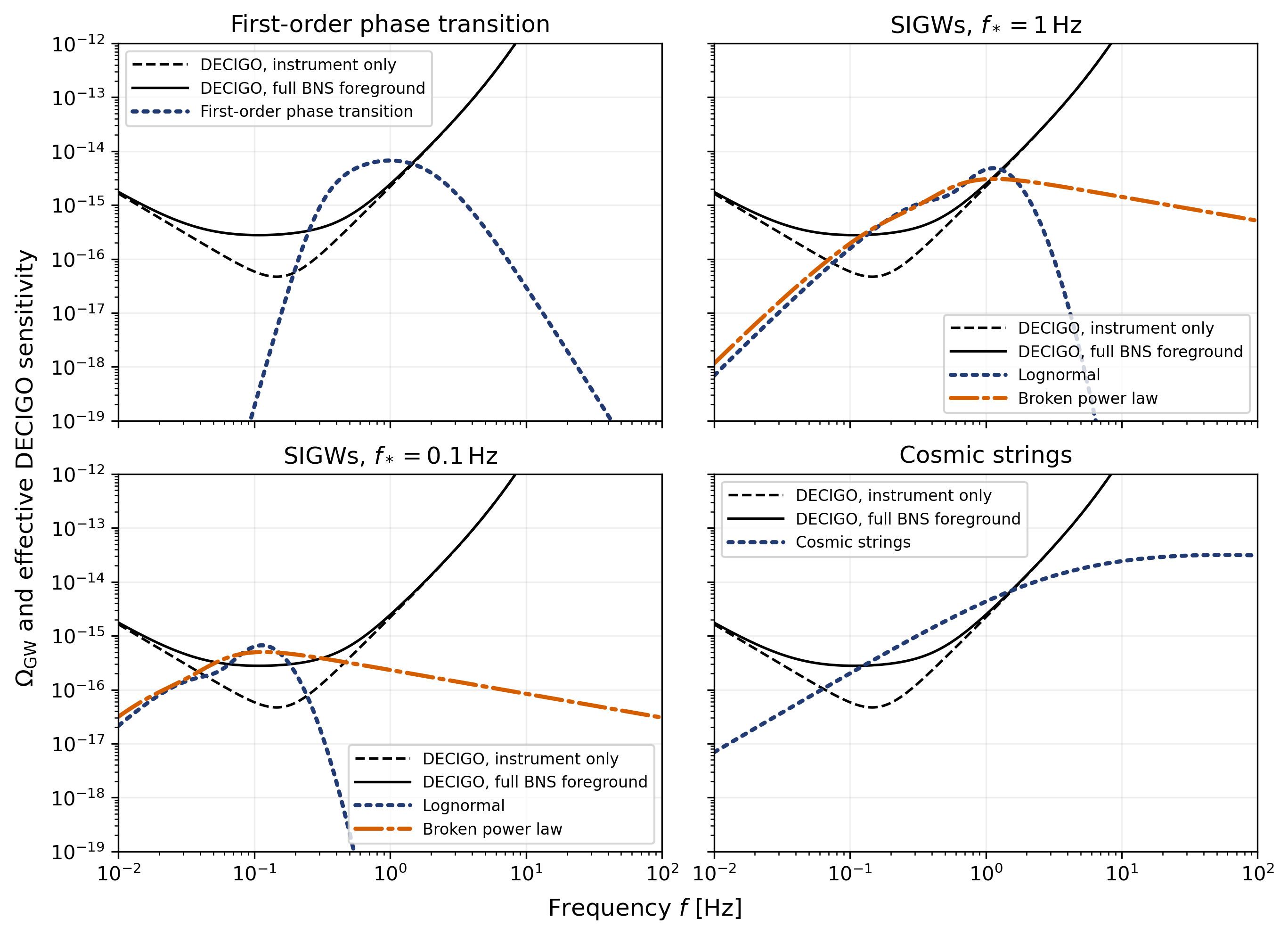}
    \caption{Fiducial gravitational wave spectra compared with the effective DECIGO sensitivity per logarithmic frequency interval. The thin dashed and thin solid curves show the instrument-only and full BNS foreground sensitivities, respectively. Dotted curves show the predicted gravitational-wave spectra from a first-order phase transition, lognormal scalar-induced waves, and cosmic strings. Dash-dot curves show the predicted gravitational-wave spectra for the broken-power-law scalar-induced benchmarks.}
    \label{fig:decigo-signals-vs-sensitivity}
\end{figure}

\begin{figure}
    \centering
    \includegraphics[width=0.9\linewidth]{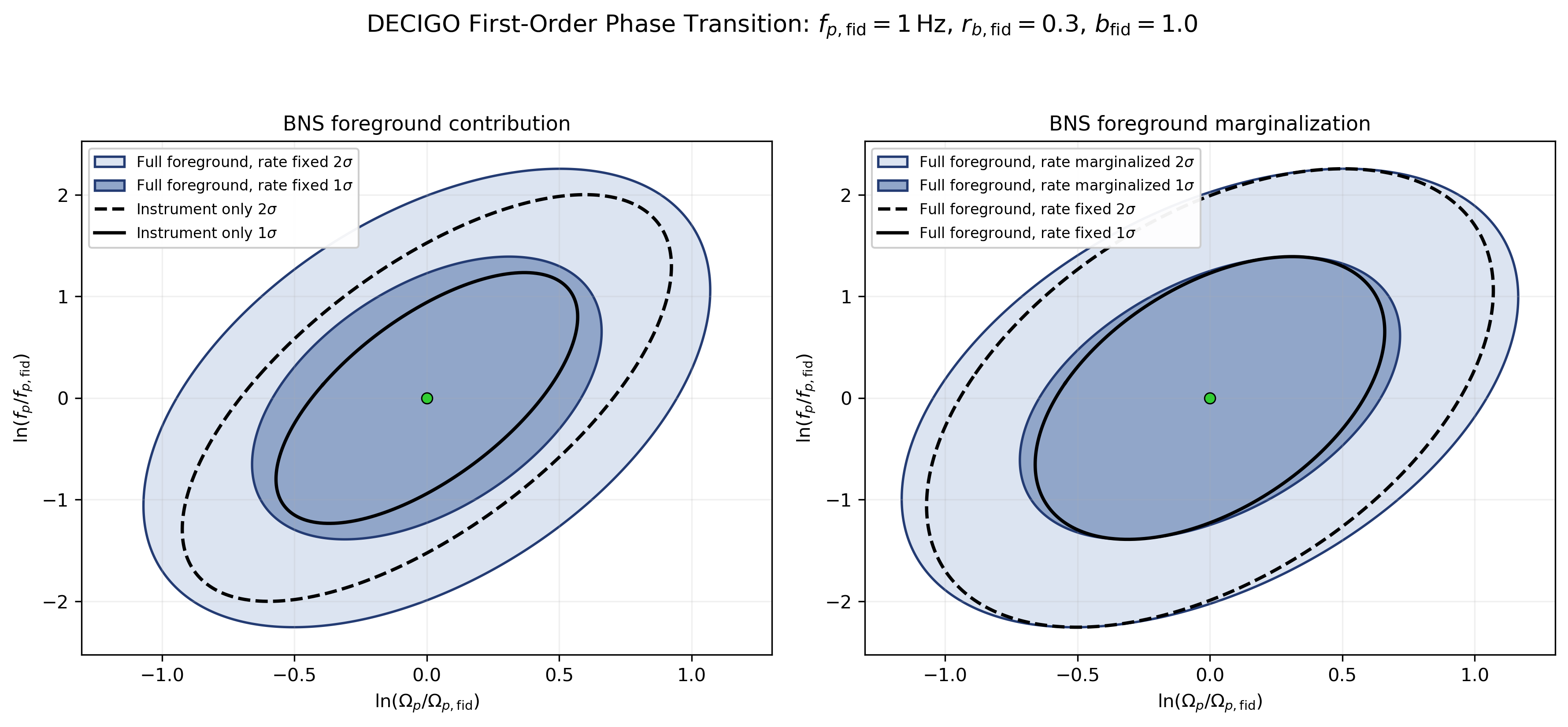}
    \caption{DECIGO Fisher constraints in the $\bigl(\ln(\Omega_p/\Omega_{p,\rm fid}),\ln(f_p/f_{p,\rm fid})\bigr)$ plane for the fiducial first-order phase-transition background. The left panel compares the instrument-only forecast (unfilled outlines) with the full BNS foreground forecast at fixed merger rate (shaded regions). The right panel compares the fixed-rate forecast (unfilled outlines) with the full-foreground forecast after marginalizing over the jointly fitted merger rate $R_0$ (shaded regions). The inner ($1\sigma$) and outer ($2\sigma$) contours enclose $68\%$ and $95\%$ joint confidence regions, respectively. All contours are marginalized over $r_b$ and $b$. The central marker in each panel indicates the fiducial signal.}
    \label{fig:fopt-ellipses}
\end{figure}

Fig.~\ref{fig:decigo-signals-vs-sensitivity} compares the fiducial signal spectra with the effective DECIGO sensitivity used in the forecasts.
Table \ref{tab:fopt-results} summarizes the first-order phase-transition forecast, and Fig.~\ref{fig:fopt-ellipses} shows the resulting Fisher projections. Including the full BNS foreground reduces the source signal-to-noise ratio from $\rho=10$ to $\rho=5.7111$ and broadens the constraints on all four spectral parameters. Marginalizing over $R_0$ increases the uncertainties in $\ln\Omega_p$, $\ln f_p$, $r_b$, and $b$ by $8.78\%$, $0.02\%$, $4.24\%$, and $2.23\%$, respectively. The merger-rate uncertainty therefore affects the reconstructed amplitude most strongly, while producing essentially no additional degradation in the peak-frequency constraint.
\begin{table}[t]
\centering
\caption{DECIGO Fisher forecast for the fiducial first-order phase-transition background. The table gives the source SNR and the marginalized one-dimensional $1\sigma$ uncertainties in the four source parameters. The full-foreground treatments include the correlated BNS contribution to the cross-correlation variance. In the final row, the source constraints also marginalize over the jointly fitted BNS merger rate.}
\label{tab:fopt-results}
\begin{ruledtabular}
\scriptsize
\begin{tabular}{lccccc}
Treatment
& $\rho$
& $\sigma_{\ln\Omega_p}$
& $\sigma_{\ln f_p}$
& $\sigma_{r_b}$
& $\sigma_b$
\\
\hline
Instrument only
& $10.0000$
& $0.377364$
& $0.817340$
& $0.219884$
& $2.928351$
\\
Full BNS foreground, rate fixed
& $5.7111$
& $0.437230$
& $0.921382$
& $0.262734$
& $4.680610$
\\
Full BNS foreground, rate marginalized
& $5.7111$
& $0.475598$
& $0.921581$
& $0.273876$
& $4.784907$
\\
\end{tabular}
\end{ruledtabular}
\end{table}

\subsection{Scalar-Induced Gravitational Wave Forecasts}
\begin{figure}[p]
    \centering
    \includegraphics[width=0.80\linewidth]
    {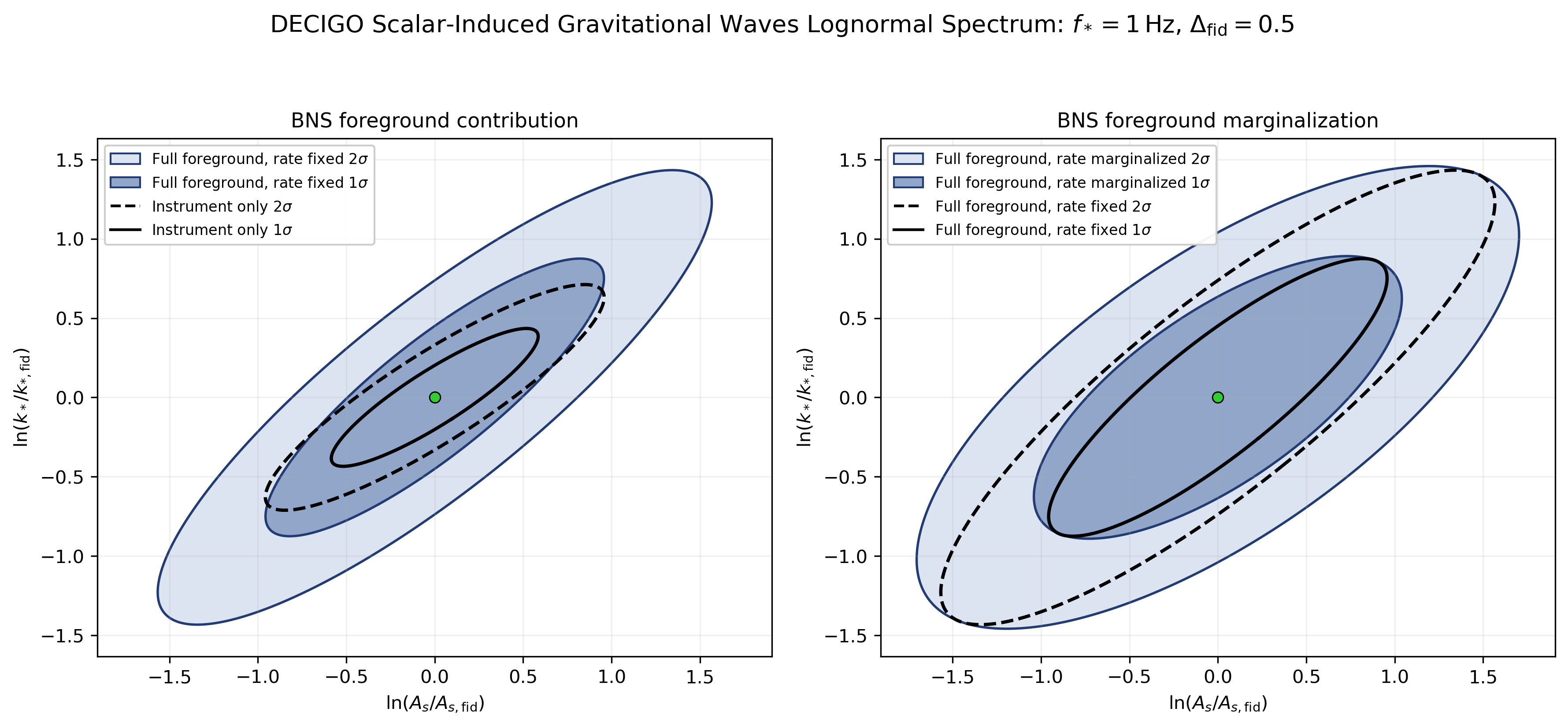}
    \vspace{0.4cm}
    \includegraphics[width=0.80\linewidth]
    {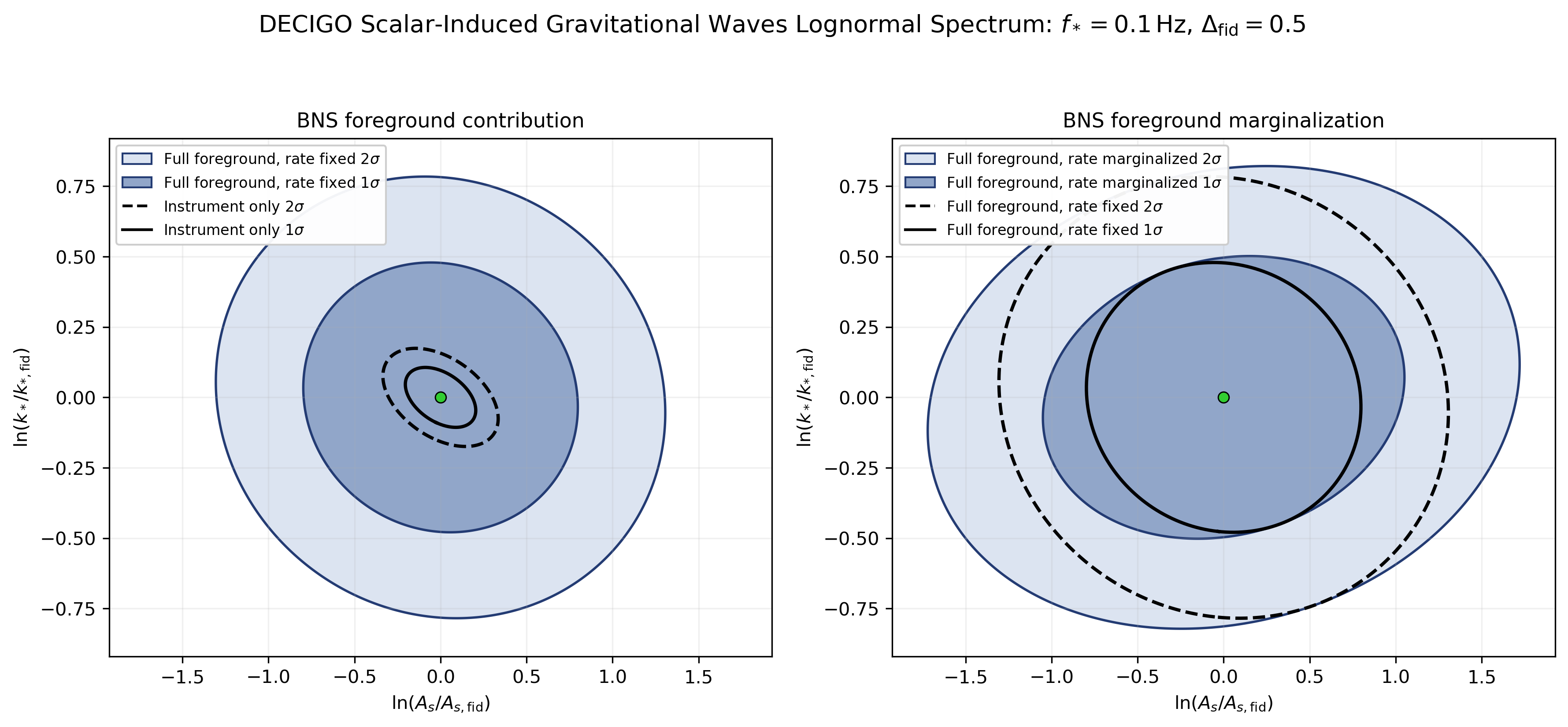}

    \caption{DECIGO Fisher constraints in the $\bigl(\ln(A_s/A_{s,\rm fid}),\ln(k_*/k_{*,\rm fid})\bigr)$ plane for scalar-induced gravitational waves generated by fiducial lognormal curvature spectra. The upper plot shows the $f_* = 1 \, \mathrm{Hz}$ benchmark and the lower plot shows the $f_* =0.1 \, \mathrm{Hz}$ benchmark, both with $\Delta_{\rm fid}=0.5$. In each plot, the left panel compares the instrument-only forecast (unfilled outlines) with the full BNS foreground forecast at fixed merger rate (shaded regions). The right panel compares the fixed-rate forecast (unfilled outlines) with the full-foreground forecast after marginalizing over the jointly fitted merger rate $R_0$ (shaded regions). The inner ($1\sigma$) and outer ($2\sigma$) contours enclose $68\%$ and $95\%$ joint confidence regions, respectively. All contours are marginalized over $\ln\Delta$. The central markers indicate the fiducial models.
    }
    \label{fig:lognormal-SIGW-ellipses}
\end{figure}

\begin{figure}[p]
    \centering

    \includegraphics[width=0.80\linewidth]
    {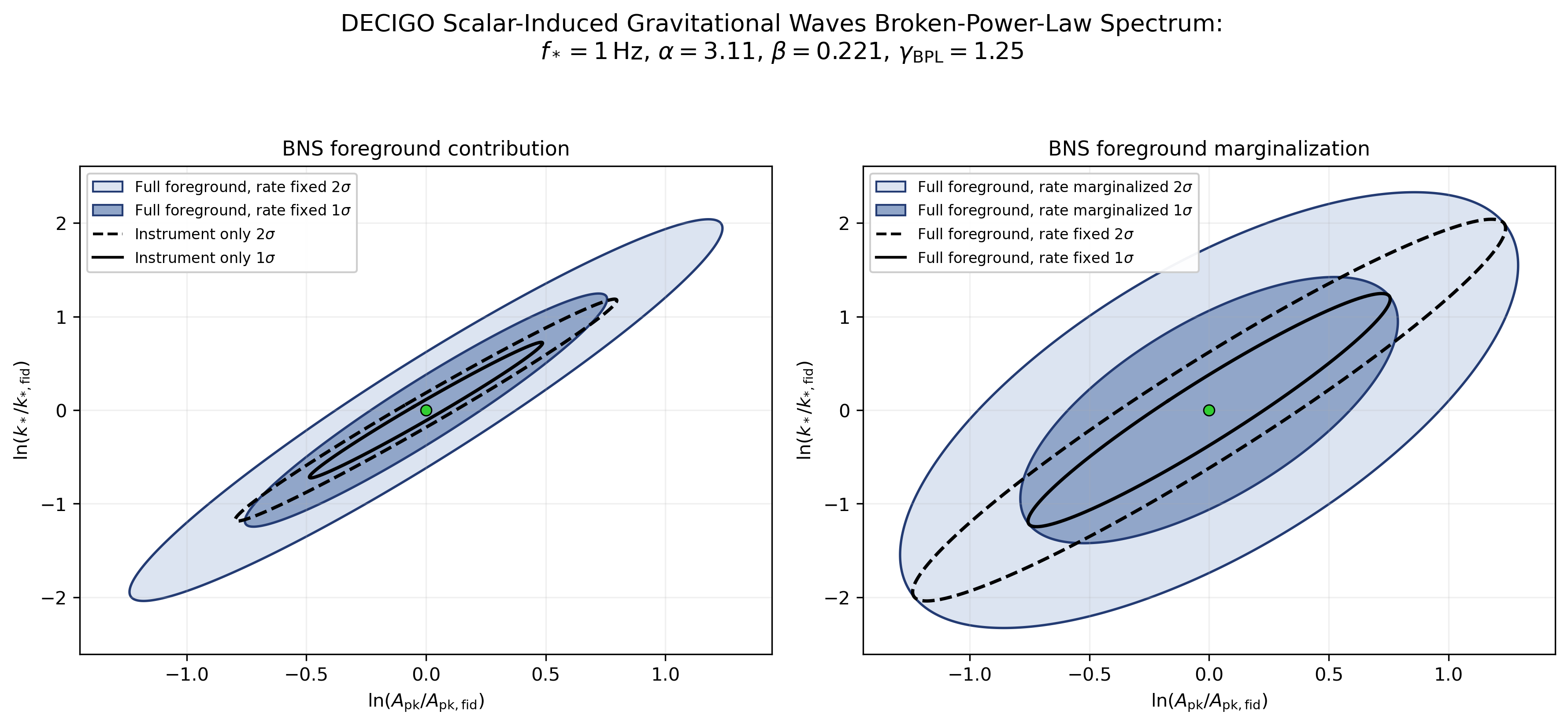}

    \vspace{0.4cm}

    \includegraphics[width=0.80\linewidth]
    {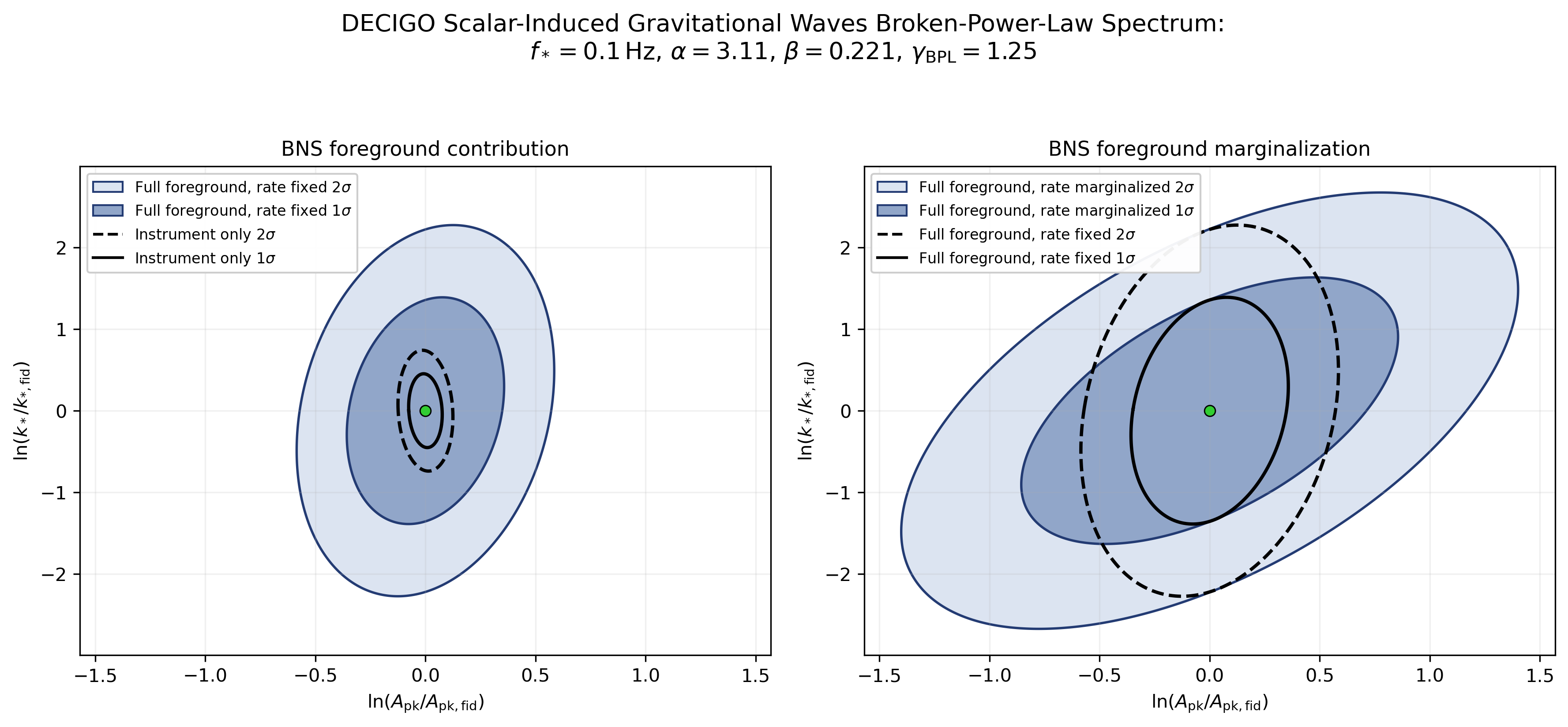}

    \caption{DECIGO Fisher constraints in the $\bigl(\ln(A_{\rm pk}/A_{{\rm pk},{\rm fid}}),\ln(k_*/k_{*,{\rm fid}})\bigr)$ plane for scalar-induced gravitational waves generated by fiducial broken-power-law curvature spectra. The upper plot shows the $f_*=1\,\mathrm{Hz}$ benchmark and the lower plot shows the $f_*=0.1\,\mathrm{Hz}$ benchmark. In both cases, the share parameters are fixed at $\alpha = 3.11$, $\beta = 0.221$, and $\gamma_{\rm BPL} = 1.25$. In each plot, the left panel compares the instrument-only forecast (unfilled outlines) with the full BNS foreground forecast at fixed merger rate (shaded regions). The right panel compares the fixed-rate forecast (unfilled outlines) with the full-foreground forecast after marginalizing over the jointly fitted merger rate $R_0$ (shaded regions). The inner ($1\sigma$) and outer ($2\sigma$) contours enclose $68\%$ and $95\%$ joint confidence regions, respectively. The central markers indicate the fiducial models.}
    \label{fig:BPL-SIGW-ellipses}
\end{figure}

Tables~\ref{tab:lognormal_sigw_results} and \ref{tab:sigw-bpl-results} summarize the DECIGO forecasts for the lognormal and broken-power-law curvature spectra, respectively. Table \ref{tab:sigw-template-comparison} summarizes the matched two-parameter comparison. Each template is evaluated at $f_*=1\,\mathrm{Hz}$ and $f_*=0.1\,\mathrm{Hz}$. Fig.~\ref{fig:lognormal-SIGW-ellipses} shows the lognormal Fisher projections, while Fig.~\ref{fig:BPL-SIGW-ellipses} shows the broken-power-law projections. We consider two lognormal parameter treatments. The three-parameter treatment varies $\ln A_s$, $\ln k_*$, and $\ln\Delta$. In the fixed-width treatment, $\Delta=0.5$ is held fixed and only $\ln A_s$ and $\ln k_*$ are varied, allowing a comparison with the broken-power-law template using the same number of fitted source parameters. For the three-parameter lognormal forecasts, the full BNS foreground reduces the signal-to-noise ratio to $\rho=3.2523$ at $f_*=1\,\mathrm{Hz}$ and $\rho=2.0028$ at $f_*=0.1\,\mathrm{Hz}$. At $f_*=1\,\mathrm{Hz}$, marginalizing over the BNS merger rate increases the uncertainties in $\ln A_s$, $\ln k_*$, and $\ln\Delta$ by $8.72\%$, $1.80\%$, and $0.01\%$, respectively, relative to the fixed-rate full-foreground treatment. At $f_*=0.1\,\mathrm{Hz}$, the corresponding increases are $31.70\%$, $4.76\%$, and $11.42\%$.

For the broken-power-law benchmarks, the full BNS foreground reduces the signal-to-noise ratio to $\rho=3.2956$ at $f_*=1\,\mathrm{Hz}$ and $\rho=2.1714$ at $f_*=0.1\,\mathrm{Hz}$. At $f_*=1\,\mathrm{Hz}$, marginalizing over the merger rate increases the uncertainties in $\ln A_{\rm pk}$ and $\ln k_*$ by $4.23\%$ and $14.17\%$, respectively. At $f_*=0.1\,\mathrm{Hz}$, these increases become $139.49\%$ and $17.57\%$. The particularly large amplitude penalty at $f_*=0.1\,\mathrm{Hz}$ is associated with the strong correlation $\operatorname{Corr}(\ln A_{\rm pk},\ln R_0)=-0.909$.

The similar full-foreground SNRs obtained for the two templates indicate that the loss of detection significance is not strongly dependent on the spectral shapes considered here. By contrast, in the two-parameter comparison, the additional degradation caused by marginalizing over the merger rate depends strongly on both the spectral template and characteristic frequency. At $f_*=1\,\mathrm{Hz}$, the lognormal template has the larger amplitude penalty, while the broken-power-law template has the larger scale penalty. At $f_*=0.1\,\mathrm{Hz}$, the broken-power-law template is more strongly affected in both parameters, particularly in its amplitude.

\begin{table}[t]
\centering
\caption{DECIGO Fisher forecasts for the scalar-induced gravitational wave backgrounds generated from the fiducial lognormal curvature spectra at $f_*=1\,{\rm Hz}$ and $f_*=0.1\,{\rm Hz}$, with $\Delta_{\rm fid}=0.5$. The table gives the source SNR and the marginalized one-dimensional $1\sigma$ uncertainties in $\ln A_s$, $\ln k_*$, and $\ln\Delta$. The full foreground treatments include the correlated BNS contribution to the cross-correlation variance.}
\label{tab:lognormal_sigw_results}
\begin{ruledtabular}
\scriptsize
\begin{tabular}{lccccc}
Benchmark
& Treatment
& $\rho$
& $\sigma_{\ln A_s}$
& $\sigma_{\ln k_*}$
& $\sigma_{\ln\Delta}$
\\
\hline
$f_*=1\,{\rm Hz}$
& Instrument only
& $10.0000$
& $0.385993$
& $0.286769$
& $0.545379$
\\
$f_*=1\,{\rm Hz}$
& Full BNS foreground, rate fixed
& $3.2523$
& $0.631374$
& $0.577495$
& $0.910112$
\\
$f_*=1\,{\rm Hz}$
& Full BNS foreground, rate marginalized
& $3.2523$
& $0.686451$
& $0.587874$
& $0.910180$
\\
$f_*=0.1\,{\rm Hz}$
& Instrument only
& $10.0000$
& $0.135003$
& $0.070223$
& $0.210198$
\\
$f_*=0.1\,{\rm Hz}$
& Full BNS foreground, rate fixed
& $2.0028$
& $0.526321$
& $0.316088$
& $0.896139$
\\
$f_*=0.1\,{\rm Hz}$
& Full BNS foreground, rate marginalized
& $2.0028$
& $0.693178$
& $0.331130$
& $0.998470$
\\
\end{tabular}
\end{ruledtabular}
\end{table}

\clearpage

\clearpage

\begin{table}[t]
\centering
\caption{
DECIGO Fisher forecasts for the scalar-induced gravitational wave
backgrounds generated from the fiducial broken-power-law curvature
spectra at $f_*=1\,{\rm Hz}$ and $f_*=0.1\,{\rm Hz}$. The shape
parameters are fixed at $\alpha=3.11$, $\beta=0.221$, and
$\gamma_{\rm BPL}=1.25$. The table gives the source SNR and the
marginalized one-dimensional $1\sigma$ uncertainties in
$\ln A_{\rm pk}$ and $\ln k_*$. The full-foreground treatments include
the correlated BNS contribution to the cross-correlation variance.
}
\label{tab:sigw-bpl-results}
\begin{ruledtabular}
\scriptsize
\begin{tabular}{lcccc}
Benchmark
& Treatment
& $\rho$
& $\sigma_{\ln A_{\rm pk}}$
& $\sigma_{\ln k_*}$
\\
\hline
$f_*=1\,{\rm Hz}$
& Instrument only
& $10.0000$
& $0.321305$
& $0.477938$
\\
$f_*=1\,{\rm Hz}$
& Full BNS foreground, rate fixed
& $3.2956$
& $0.499184$
& $0.821919$
\\
$f_*=1\,{\rm Hz}$
& Full BNS foreground, rate marginalized
& $3.2956$
& $0.520304$
& $0.938351$
\\
$f_*=0.1\,{\rm Hz}$
& Instrument only
& $10.0000$
& $0.050300$
& $0.298365$
\\
$f_*=0.1\,{\rm Hz}$
& Full BNS foreground, rate fixed
& $2.1714$
& $0.235765$
& $0.916472$
\\
$f_*=0.1\,{\rm Hz}$
& Full BNS foreground, rate marginalized
& $2.1714$
& $0.564642$
& $1.077455$
\\
\end{tabular}
\end{ruledtabular}
\end{table}

\begin{table}[t]
\centering
\caption{
Percentage increase in the source-parameter uncertainties caused by
fitting and marginalizing over the BNS merger rate. The percentages
are measured relative to the corresponding fixed-rate,
full-foreground forecast and are calculated as
$(\sigma_{\rm marg}-\sigma_{\rm fixed})/\sigma_{\rm fixed}\times100\%$.
For this matched two-parameter comparison, the lognormal width and the
broken-power-law shape parameters are held fixed, while only the
amplitude and characteristic scale are varied. Both full-foreground
treatments include the correlated BNS contribution to the
cross-correlation variance.
}
\label{tab:sigw-template-comparison}
\begin{ruledtabular}
\begin{tabular}{llccc}
Benchmark
& Template
& Amplitude parameter
& $\sigma_{\rm amplitude}$ increase
& $\sigma_{\ln k_*}$ increase
\\
\hline
$f_*=1\,{\rm Hz}$
& Lognormal
& $\ln A_s$
& $31.67\%$
& $2.45\%$
\\
$f_*=1\,{\rm Hz}$
& Broken power law
& $\ln A_{\rm pk}$
& $4.23\%$
& $14.17\%$
\\
$f_*=0.1\,{\rm Hz}$
& Lognormal
& $\ln A_s$
& $28.26\%$
& $4.80\%$
\\
$f_*=0.1\,{\rm Hz}$
& Broken power law
& $\ln A_{\rm pk}$
& $139.49\%$
& $17.57\%$
\\
\end{tabular}
\end{ruledtabular}
\end{table}

\clearpage

\clearpage

\subsection{Forecast for Gravitational Waves from Cosmic Strings}
\begin{figure}[p]
    \centering

    \includegraphics[width=0.62\linewidth]
    {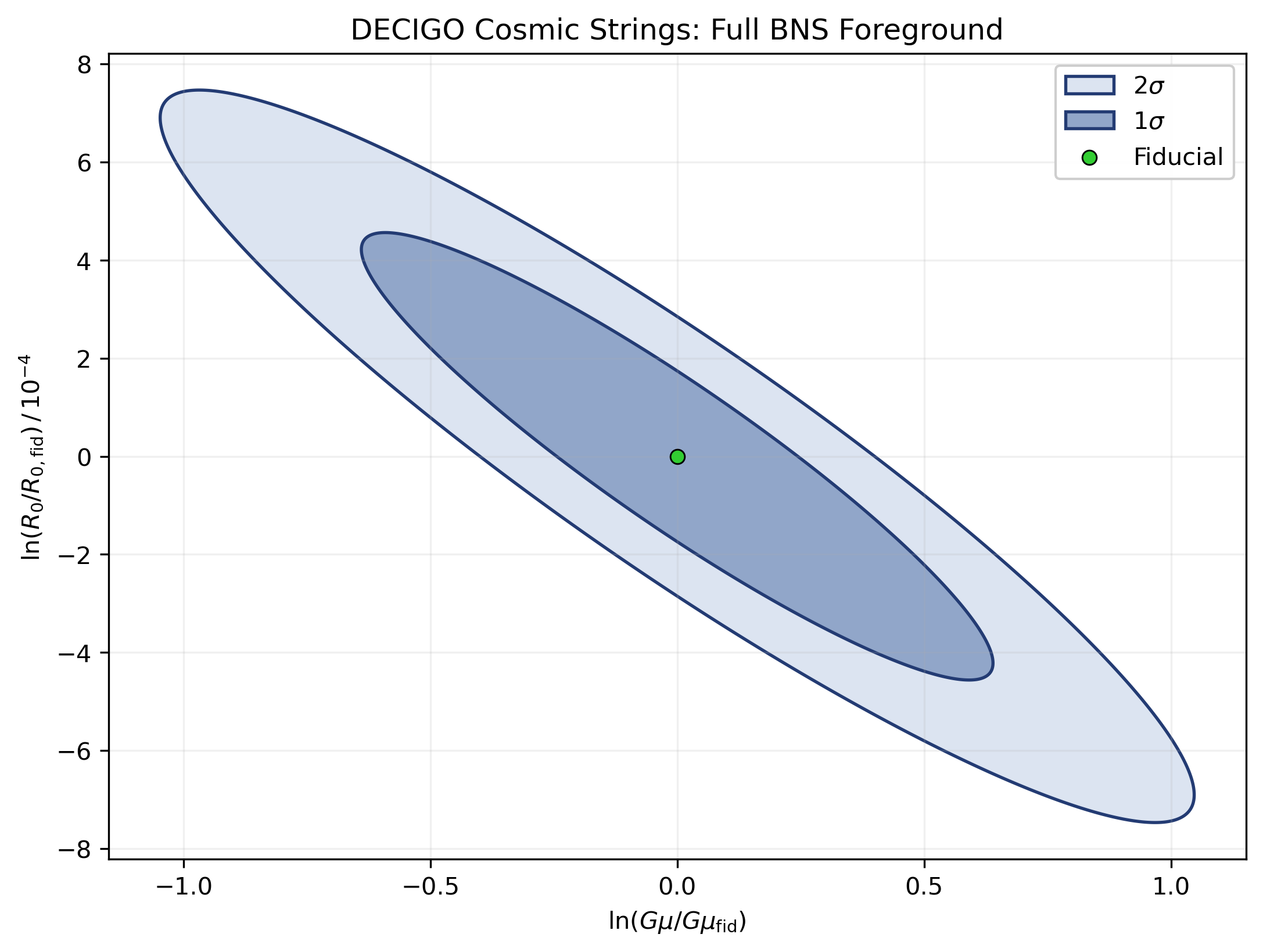}

    \vspace{0.4cm}

    \includegraphics[width=0.67\linewidth]
    {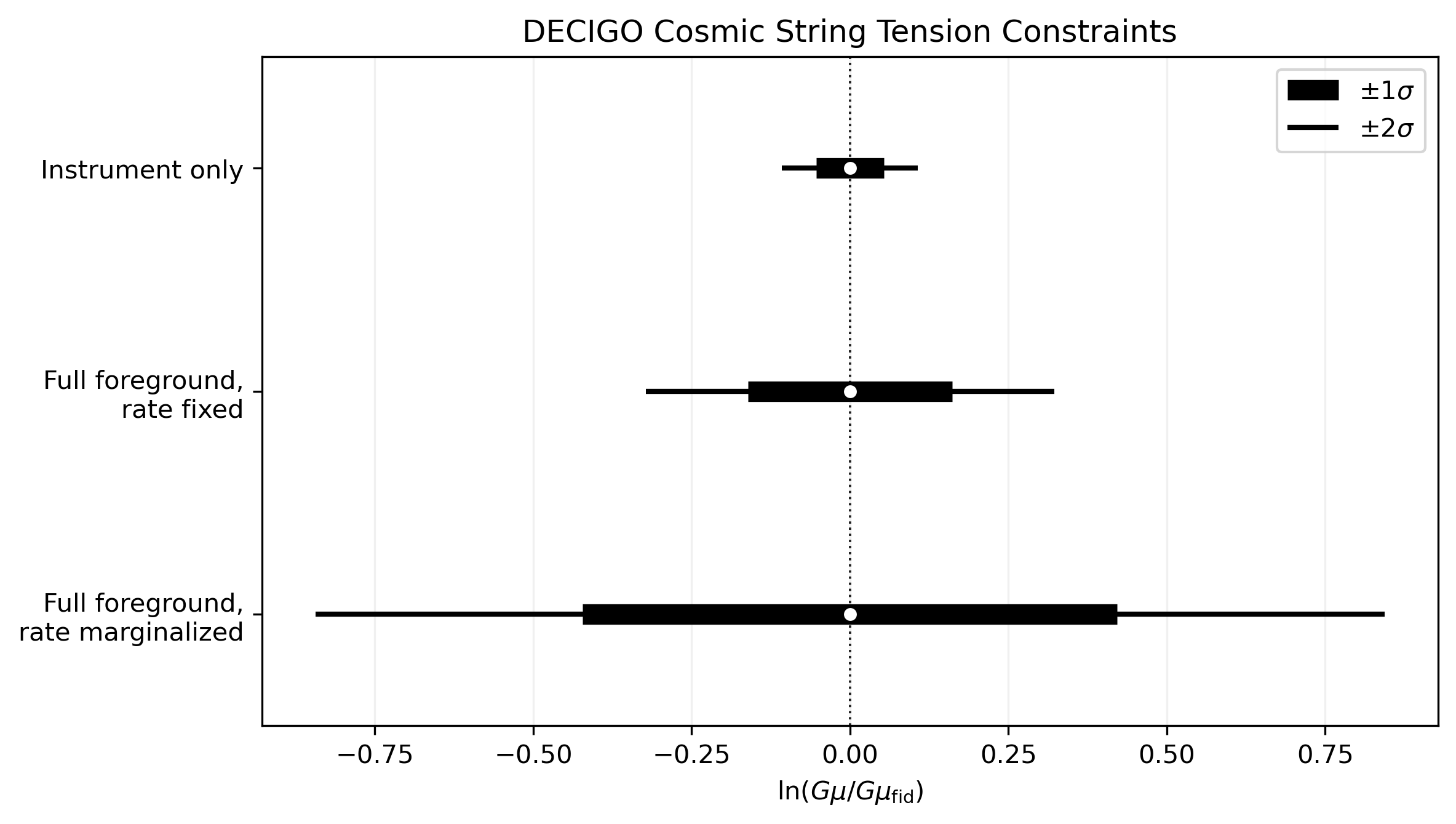}

    \caption{DECIGO Fisher constraints for the fiducial cosmic string background. The upper plot shows the joint constraints on the string tension $G_{\mu}$ and the BNS merger rate $R_0$ with the full BNS foreground. The horizontal axis shows $\ln(G\mu/G\mu_{\rm fid})$, and the vertical axis shows $\ln(R_0/R_{0,\rm fid})$ in units of $10^{-4}$, with $R_{0, \rm fid} = 100 \,\mathrm{Gpc}^{-3}\,\mathrm{yr}^{-1}$. The inner ($1\sigma$) and outer ($2\sigma$) shaded regions enclose $68\%$ and $95\%$ joint confidence regions, respectively. The negative tilt of the ellipses indicates a strong anti-correlation between the inferred string tension and merger rate. The lower plot compares the one-dimensional string-tension constraints for the instrument-only, fixed-rate full-foreground, and rate-marginalized full-foreground forecasts. Thick and thin horizontal bars shows the $\pm1\sigma$ and $\pm2\sigma$ intervals, respectively. Both full-foreground forecasts include the correlated BNS contribution to the cross-correlation variance. The central markers in both plots indicate the fiducial values.}
    \label{fig:cosmic-string-constraints}
\end{figure}

Table~\ref{tab:cosmic string-results} summarizes the cosmic string
forecast. Fig.~\ref{fig:cosmic-string-constraints} shows the joint
constraints on the string tension and BNS merger rate together with
the one-dimensional string-tension uncertainties across the three
foreground treatments. Including the correlated BNS foreground contribution to the estimator variance, the full BNS foreground reduces the source SNR from $10$ to $3.5134$ and increases the fixed-rate uncertainty in $\ln G\mu$ from $0.053702$ to $0.161069$. Marginalizing over the BNS merger rate further increases this uncertainty to $0.421935$, an increase of $161.96\%$ relative to the fixed-rate full-foreground result. This degradation is associated with the strong negative correlation $\operatorname{Corr}[\ln(G\mu),\ln(R_0/R_{0,\rm fid})]=-0.924$. Among the fitted source parameters considered here, $\ln G\mu$ exhibits the largest fractional increase in uncertainty caused by marginalizing over the BNS merger rate.
\begin{table}[t]
\centering
\caption{
DECIGO Fisher forecast for the fiducial cosmic string background with $(G\mu)_{\rm fid}=2.64086\times10^{-20}$. The table gives the source
SNR and the marginalized one-dimensional $1\sigma$ uncertainty in $\ln G\mu$. The full-foreground treatments include the correlated BNS foreground contribution to the cross-correlation variance. In the
final row, the string-tension constraint also marginalizes over the jointly fitted BNS merger rate.
}
\label{tab:cosmic string-results}
\begin{ruledtabular}
\scriptsize
\begin{tabular}{lcc}
Treatment
& $\rho$
& $\sigma_{\ln (G\mu)}$
\\
\hline
Instrument only
& $10.0000$
& $0.053702$
\\
Full BNS foreground, rate fixed
& $3.5134$
& $0.161069$
\\
Full BNS foreground, rate marginalized
& $3.5134$
& $0.421935$
\\
\end{tabular}
\end{ruledtabular}
\end{table}

\clearpage

\subsection{Analytical Interpretation of Foreground Induced Parameter Degradation}
To understand why merger-rate uncertainty affects some source parameters more than others, write the full-foreground Fisher matrix for the source parameters $\boldsymbol{\theta}$ and the logarithmic merger rate $\lambda=\ln(R_0/R_{0,\rm fid})$ as
\begin{equation}
\boldsymbol{F}
=
\begin{pmatrix}
\boldsymbol{A} & \boldsymbol{B}\\
\boldsymbol{B}^{T} & C
\end{pmatrix},
\end{equation}
where $\boldsymbol{A}$ is the source Fisher block, $C$ is the merger-rate Fisher element, and $\boldsymbol{B}$ is the cross block. The source covariances with the rate fixed and marginalized are
\begin{equation}
\boldsymbol{\Sigma}_{\rm fixed}=\boldsymbol{A}^{-1},
\qquad
\boldsymbol{\Sigma}_{\rm marg}
=
\left(
\boldsymbol{A}-\frac{\boldsymbol{B}\boldsymbol{B}^{T}}{C}
\right)^{-1}.
\end{equation}
The subtracted term has rank at most one, so freeing a single foreground parameter reduces information along at most one direction in source-parameter space. That direction can involve several source parameters. Let $r_{i\lambda}$ be the correlation between $\theta_i$ and $\lambda$ in the full joint covariance $\boldsymbol{F}^{-1}$. For a Gaussian forecast, conditioning on the merger rate gives $\sigma_{i,\rm fixed}^2=\sigma_{i,\rm marg}^2(1-r_{i\lambda}^2)$, and hence
\begin{equation}
\frac{\sigma_{i,\rm marg}}{\sigma_{i,\rm fixed}}
=
\frac{1}{\sqrt{1-r_{i\lambda}^2}}.
\label{eq:marginalization_degradation}
\end{equation}
Appendix \ref{app:gaussian-uncertainty} derives this relation in more detail. Both uncertainties are marginalized over all other source parameters. Thus, it is the magnitude of the correlation, not its sign, that determines the increase in uncertainty. 

For the cosmic-string tension, $r_{i\lambda}\simeq-0.9243$ corresponds to an uncertainty increase by a factor of $2.62$ ($161.96\%$). For the broken-power-law amplitude at $f_*=0.1\,\mathrm{Hz}$, $r_{i\lambda}\simeq-0.9087$ gives a factor of $2.39$ ($139.49\%$). These large penalties arise when changes in the source spectrum can be partly offset by changing the BNS merger rate over the frequencies that carry the most Fisher information.

\clearpage

\section{Conclusion}\label{conclusion}
We have investigated how a BNS foreground and uncertainty in its merger-rate normalization affect DECIGO forecasts for stochastic gravitational wave backgrounds from first-order phase transitions, scalar-induced gravitational waves, and cosmic strings. Each source benchmark was normalized to an instrument-only SNR of $\rho=10$. Including the full BNS foreground reduced the source SNR in every case, while jointly fitting and marginalizing over $R_0$ produced an additional loss of parameter information. Crucially, these two effects are distinct. The foreground’s presence degrades detection significance across all sources, while the penalty from merger-rate uncertainty depends strongly on the source considered.

For the phase-transition benchmark, the additional degradation from marginalizing over $R_0$ was modest, with the largest increase being $8.78\%$ in the uncertainty on $\ln\Omega_p$.

For the scalar-induced backgrounds, the effect depended on both characteristic frequency and curvature-spectrum shape. Although the lognormal and broken-power-law templates exhibited similar foreground-induced reductions in SNR, their parameter uncertainties responded differently to marginalization over $R_0$. The most pronounced scalar-induced result occurred for the broken-power-law amplitude at $f_*=0.1\,\mathrm{Hz}$, whose uncertainty increased by $139.49\%$, driven by its strong correlation with the BNS merger rate.

For the cosmic string benchmark, marginalizing over the BNS merger rate increased the uncertainty in $\ln(G\mu)$ by $161.96\%$ relative to the fixed-rate full-foreground result, representing the largest fractional degradation among the fitted source parameters considered here.

Natural extensions of this work include jointly fitting additional BNS population parameters, incorporating external constraints on the merger rate from individually resolved binaries, and allowing the foreground covariance to vary with the population model. A broader range of primordial curvature spectra and cosmic string network prescriptions would test the model dependence of the source constraints, while mapping the phase-transition spectral parameters to the underlying transition dynamics would provide a more direct connection to particle physics.

Additionally, the reported full-foreground SNRs include BNS foreground fluctuations in the variance but assume the mean foreground spectrum is known at the fiducial merger rate. Marginalizing over the rate therefore changes the Fisher uncertainties, not the reported SNRs. We leave for future work quantifying how an unknown merger rate affects the detectability of the cosmological signal.

\section*{Acknowledgements}
This work is supported by the National Science Foundation under grant NSF-PHY-2310363. Claude Sonnet 4.6 (Anthropic) was used for assistance with text editing.

\appendix
\section{Derivation of the Fixed-Rate and Marginalized Uncertainty Relation}
\label{app:gaussian-uncertainty}
We show the derivation of Eq.~\eqref{eq:marginalization_degradation} using the joint Gaussian Fisher approximation, which can be understood using the standard properties of Fisher information matrices and Gaussian covariance matrices \cite{Tegmark:1996bz}. Specifically, this equation comes from comparing the full width of the joint distribution in the source parameter with the width of a slice at a fixed BNS merger rate. Consider one source parameter $\theta_i$ and the logarithmic BNS merger-rate parameter $\lambda=\ln(R_0/R_{0,\rm fid})$, with all other source parameters marginalized over. Let $\delta\theta_i$ and $\delta\lambda$ denote shifts from their joint-fit means. We define the standardized variables
\begin{equation}\label{eq:shift-in-source-params}
x=\frac{\delta\theta_i}{\sigma_{i,\rm marg}},
\qquad
y=\frac{\delta\lambda}{\sigma_\lambda},
\end{equation}
where $\sigma_{i,\rm marg}$ and $\sigma_\lambda$ are the standard deviations from their joint fit. By construction, $x$ and $y$ each have variance $1$ and their covariance equals their correlation, which we denote by $r\equiv r_{i\lambda}$. With both parameters in standard-deviation units, we write the covariance matrix as
\begin{equation}
\boldsymbol{\Sigma_{xy}} =
    \begin{pmatrix}
    1 & r \\ r & 1
    \end{pmatrix},
\end{equation}
such that its inverse is
\begin{equation}
    \boldsymbol{\Sigma}_{xy}^{-1} = \frac{1}{1-r^2} \ 
    \begin{pmatrix}
        1 & -r \\ -r & 1
    \end{pmatrix}.
\end{equation}
Under the joint Gaussian Fisher approximation, the standardized variables $x$ and $y$ have the joint density
\begin{equation}
    p(x,y) \propto \exp{
    \left[
    -\frac{1}{2} 
    \begin{pmatrix}
        x & y
    \end{pmatrix}
    \boldsymbol{\Sigma_{xy}^{-1}}
    \begin{pmatrix}
        x \\ y
    \end{pmatrix}
    \right].
                        }
\end{equation}
Multiplying out the expression in the exponent, we have
\begin{equation}
    \begin{aligned}
\begin{pmatrix}x&y\end{pmatrix}
\boldsymbol{\Sigma}_{xy}^{-1}
\begin{pmatrix}x\\y\end{pmatrix}
&=\frac{1}{1-r^2}
\begin{pmatrix}x&y\end{pmatrix}
\begin{pmatrix}x-ry\\y-rx\end{pmatrix}\\
&=\frac{x(x-ry)+y(y-rx)}{1-r^2}\\
&=\frac{x^2-2rxy+y^2}{1-r^2}.
\end{aligned}
\end{equation}
we have
\begin{equation}
p(x,y)
\propto
\exp\left[-\frac{x^2-2rxy+y^2}{2(1-r^2)}\right].
\end{equation}
To isolate the dependence on $x$, complete the square
\begin{equation}
\begin{aligned}
x^2-2rxy+y^2
&=x^2-2rxy+r^2y^2-r^2y^2+y^2\\
&=(x-ry)^2+(1-r^2)y^2
\end{aligned}
\end{equation}
and express the probability density as 
\begin{equation}
p(x,y)\propto
\underbrace{\exp\left[-\frac{(x-ry)^2}{2(1-r^2)}\right]}_{\text{depends on }x}
\underbrace{\exp\left[-\frac{y^2}{2}\right]}_{\text{constant once }y\text{ is fixed}}.
\end{equation}
Once a value of $y$ is chosen, the second term in this expression is just a number that does not change how wide the distribution is in $x$. The first term is a Gaussian in $x$ with mean $ry$ and variance $1-r^2$, therefore
\begin{equation}
\operatorname{Var}(x \mid y)=1-r^2.
\end{equation}
Through Eq.~\eqref{eq:shift-in-source-params} we convert $x$ back to the source parameter
\begin{equation}
    \delta\theta_i=\sigma_{i,\rm marg}x.
\end{equation}
The expected value is
\begin{equation}
\mathbb E[\delta\theta_i\mid y]
=\sigma_{i,\rm marg}\mathbb E[x\mid y].
\end{equation}
Therefore the deviation from the conditional mean at fixed $y$ is
\begin{equation}
    \delta\theta_i-\mathbb E[\delta\theta_i\mid y]
=\sigma_{i,\rm marg}\bigl(x-\mathbb E[x\mid y]\bigr).
\end{equation}
Squaring this distance and taking its average, we obtain
\begin{equation}
    \begin{aligned}
\operatorname{Var}(\delta\theta_i\mid y)
&=\mathbb E\!\left[
\sigma_{i,\rm marg}^2\bigl(x-\mathbb E[x\mid y]\bigr)^2
\mid y\right]\\
&=\sigma_{i,\rm marg}^2\operatorname{Var}(x\mid y).
\end{aligned}
\end{equation}
Since $y$ is held fixed, $\operatorname{Var}(\delta\theta_i\mid y)$ is the fixed-rate variance $\sigma_{i,\rm fixed}^2$. Substituting $\operatorname{Var}(x\mid y)=1-r^2$ gives
\begin{equation}
\sigma_{i,\rm fixed}^2
=\sigma_{i,\rm marg}^2\operatorname{Var}(x\mid y)
=\sigma_{i,\rm marg}^2(1-r^2).
\end{equation}
Now take the square root and divide:
\begin{equation}
\sigma_{i,\rm fixed}
=\sigma_{i,\rm marg}\sqrt{1-r^2}
\quad\Longrightarrow\quad
\boxed{
\frac{\sigma_{i,\rm marg}}{\sigma_{i,\rm fixed}}
=\frac{1}{\sqrt{1-r_{i\lambda}^2}}
}.
\end{equation}

\bibliography{references}

\end{document}